%% file: draft_v1.tex
\documentclass[sigconf, nonacm]{acmart}

\usepackage{pvldb}% VLDB/PVLDB formatting overrides, see pvldb.sty for details.
\input{preamble}

\renewcommand\vldbdoi{XX.XX/XXX.XX}
\renewcommand\vldbpages{XXX-XXX}
\renewcommand\vldbavailabilityurl{https://github.com/stevefxz/Frontier-CoM} 

\begin{document}
\title{High-Value Compact Region Discovery via Center-of-Mass-Guided Adaptive Search}

%%
%% The "author" command and its associated commands are used to define the authors and their affiliations.
\author{Xingzhong Fan}
\affiliation{%
  \institution{University of Rochester}
  \city{Rochester}
  \country{USA}
}
\email{xfan17@ur.rochester.edu}

\author{Fatemeh Nargesian}
\affiliation{%
  \institution{University of Rochester}
  \city{Rochester}
  \country{USA}
}
\email{fnargesian@rochester.edu}

\author{Nikolaus Augsten}
\affiliation{%
  \institution{University of Salzburg}
  \city{Salzburg}
  \country{Austria}
}
\email{nikolaus.augsten@plus.ac.at}

\begin{abstract}
Scientific data from weather radar, brain imaging, and molecular-cloud observations are commonly represented as three-dimensional scalar fields, where voxel values represent quantities such as radar reflectivity, functional correlation, and emission intensity. The region discovery problem involves identifying high-valued, spatially connected, and geometrically compact voxel regions of arbitrary sizes. We formulate region discovery as a set optimization problem that balances total voxel value and geometric compactness. We propose \textsc{Frontier-CoM}, which combines voxel values with scale-compensated center-of-mass (CoM) displacement into a local gain that guides the addition of neighboring voxels and determines when region growth stops. The method incrementally updates the CoM as voxels are added, enabling constant-time scoring of each neighboring voxel. We establish theoretical guarantees for adaptive stopping and analyze solution quality. Experiments on synthetic data show that \textsc{Frontier-CoM} accurately recovers ground-truth region sizes and achieves comparable solution quality with orders-of-magnitude speedups over fixed-size optimization baselines. A brain imaging case study demonstrates that \textsc{Frontier-CoM} discovers neuroscientifically meaningful regions.
\end{abstract}

\maketitle

\vldbtopmatter

\input{intro}

\input{clean-problemdef}
\input{method}

\input{analysis}

\input{baseline}
\input{evaluation}

\input{usecase}

\input{relatedwork}
\input{discussion}

\end{document}

%% file: preamble.tex
\usepackage{algorithm}
\usepackage{algpseudocode}

\newcommand{\todo}[1]{\textcolor{yellow}
{#1}}
\newcommand{\eat}[1]{}

%% file: intro.tex
\section{Introduction}
\label{sec:intro}

Across the natural sciences, many physical phenomena manifest as localized structures in spatial data. In weather radar data, precipitation cores form contiguous high-reflectivity structures, with individual cores emerging, merging, and dissipating~\cite{dixon1993titan,moroda2021structure}. Within molecular clouds, protostars form as compact, centrally concentrated clumps~\cite{men2012multi}. Brain imaging likewise reveals localized regions of high functional correlation~\cite{tomasi2010ultrafast,dongiovanni2016select}. Despite their distinct formation mechanisms, these phenomena share a common spatial pattern: high-valued, spatially connected, and geometrically compact regions. Such data can be represented as three-dimensional (3D) regular grids, where cells correspond to voxels and voxel values define a 3D scalar field~\cite{lustosa2016database}. 

% I removed the word "adptive" as it is only becoming clearer later.

Given such a field, %adaptive  
the {\em region discovery} problem  involves querying scientific array data for high-valued, spatially connected, and geometrically compact voxel regions of arbitrary sizes. %without prespecified sizes. 
We seek to maximize the total voxel value of a region while penalizing the dispersion of its voxels around their spatial center.
Since region value and radial dispersion grow at different rates as the region expands, we scale the dispersion penalty with region size to balance their contributions. Region discovery thus poses three challenges.
First, identifying high-valued, spatially connected, and geometrically compact regions over a voxel grid is a combinatorial set function optimization problem, even for a fixed region size.
While considering spatially connected regions reduces the number of voxel subsets to consider, enumerating the candidate regions remains difficult, as even counting them is \#P-complete in general~\cite{MaJYZ26}.
Second, directly optimizing both the region and its unknown size leads to a mixed-integer nonlinear programming (MINLP) formulation, which is NP-hard in general. Searching over candidate sizes with a fixed-size solver requires repeated optimization, motivating a search strategy that explores regions of different sizes in a single run. Third, evaluating the quality of discovered regions is challenging, as establishing ground-truth regions in scientific data often requires domain knowledge for validation. This calls for a tractable way to obtain reliable optimization-based reference solutions.
%Second, not knowing the set size while directly optimizing both the region and its size leads to a mixed-integer nonlinear programming (MINLP) formulation, which is NP-hard. Third, finding an optimal region and certifying optimality can become costly as the number of candidate voxels grows, limiting the use of exact optimization as an interactive solution at scale. 

In data management literature, package query and array-query systems support scalable set selection and multidimensional data processing~\cite{brucato2018package,mai2023scaling,brown2010overview,baumann1998multidimensional,kalinin2015searchlight}. 
Package queries select groups of tuples while optimizing set-level objectives, as expressed in PaQL~\cite{brucato2018package}. SketchRefine~\cite{brucato2018package} and Progressive Shading~\cite{mai2023scaling} scale package query evaluation by partitioning tuples and solving smaller optimization problems. Both methods rely on linear objectives and constraints. Adapting them to region discovery requires preserving spatial connectivity across partitions and handling a nonlinear dispersion penalty that depends on the region's center and size.
Spatial region queries either restrict the search to regions with fixed shapes and sizes~\cite{choi2012scalable,feng2016towards,choi2019progressive} or support connected regions of arbitrary shape under explicit edge-length, cost, or size constraints~\cite{cao2014retrieving,chen2020optimal,skoutas2021discovering}.
Existing approaches satisfy only subsets of these requirements and cannot jointly identify high-valued, spatially connected, and geometrically compact regions without a prespecified size. 

We formulate {\em region discovery} as a set optimization problem over spatially connected voxel regions of arbitrary sizes, maximizing total voxel value minus a size-scaled radial dispersion penalty. While mixed-integer programming can model this problem, a specialized search algorithm can directly exploit its spatial structure. To this end, we propose \textsc{Frontier-CoM}, a beam-search algorithm that evaluates each candidate voxel using a local gain combining voxel value with scale-compensated center-of-mass (CoM) displacement. The gain provides a lower bound on the marginal gain of the optimization objective and guides both candidate selection and adaptive stopping. By incrementally maintaining the spatial center and search frontier, \textsc{Frontier-CoM} enables constant-time scoring of each frontier voxel without rescanning the growing region. We make the following contributions.

\begin{itemize}
  \item We formulate the region discovery problem with a size-scaled radial dispersion penalty and introduce a fixed-size surrogate for quality evaluation (Sections~\ref{sec:problem} and~\ref{sec:baseline}).
  \item We develop \textsc{Frontier-CoM}, an efficient search algorithm that uses a novel one-step gain balancing voxel values and scale-compensated CoM displacement to guide region growth and adaptive stopping (Section~\ref{sec:method}).
  \item We establish theoretical guarantees for adaptive stopping and fixed-size solution quality (Sections~\ref{sec:theory} and~\ref{sec:baseline}), and demonstrate the effectiveness and efficiency of \textsc{Frontier-CoM} on synthetic (Section~\ref{sec:evaluation}) and real-world fMRI data (Section~\ref{sec:brain-case}).
\end{itemize}

%% file: clean-problemdef.tex
\section{Problem Definition}
\label{sec:problem}

We consider a three-dimensional scalar field defined over a finite regular grid of unit-spaced points. We call these points ``voxels''. Let $V$ denote the voxel set and $v \in V$ an individual voxel. Each voxel $v$ has a spatial coordinate $x_v \in \mathbb{R}^3$ and a nonnegative value $c_v \in \mathbb{R}_{\geq 0}$. The voxel values define a scalar field $c: V \rightarrow \mathbb{R}_{\geq 0}$, where $c(v)=c_v$. The interpretation of $c_v$ depends on the application; larger values correspond to stronger signals of interest. The scalar field is represented as an undirected graph $G=(V,E)$, where each voxel corresponds to a node and an edge connects two voxels that share a face in the 3D grid. Each node $v$ retains its coordinate $x_v$ and value $c_v$. When clear from the context, we eliminate reference to scalar field $c$ from notation. 

Let $V_{\mathrm{cand}}\subseteq V$ denote the set of candidate voxels. A candidate region is a nonempty subset $S \subseteq V_{\mathrm{cand}}$ with size $k=|S|$. Let $G[S]$ denote the subgraph of $G$ induced by $S$. A region $S$ is spatially connected if $G[S]$ is connected. We define the total value of a candidate region as $R(S)=\sum_{v\in S}c_v$. A larger $R(S)$ indicates that the region contains a stronger overall signal of interest.

We take into account the geometrical compactness of a candidate region. In three dimensions, a sphere provides a natural reference for geometric compactness, as it concentrates volume around its center. 
We measure the geometric compactness of a candidate
region using its total radial dispersion~\cite{labetski20233d}. For a
nonempty region $S \subseteq V_{\mathrm{cand}}$
with $k=|S|$, the compactness of a region is defined as
\begin{equation}
D(S)
=
\sum_{v\in S}
\left\|
x_v-\frac{1}{k}\sum_{u\in S}x_u
\right\|_2.
\label{eq:dgeo}
\end{equation}

Here, $D(S)$ is the sum of Euclidean distances from all voxels to their mean spatial location. For regions of equal size, a smaller $D(S)$ indicates a more spatially concentrated region.

Our goal is to discover high-valued and geometrically compact regions from $V_{\mathrm{cand}}$. We do not fix the region size in advance. Since both region value and radial dispersion vary with region size, we examine their scaling as follows. For a shape-regular 3D region of size $k=|S|$, its volume is proportional to $k$, so its linear dimensions scale as $k^{1/3}$. Hence, its mean Euclidean distance from the spatial center scales as $k^{1/3}$, giving $D(S)=\Theta(k^{4/3})$. Similarly, since voxel values $c_v$ are nonnegative, the region value $R(S)$ does not decrease as voxels are added, but its growth rate depends on their values. 
Because geometric compactness, $D(S)$, and region value, $R(S)$, grow at different rates, to find desired regions, we consider a penalized (scalarized) formulation for our optimization problem. 
We want to maximize $R(S)$  and minimize $D(S)$; both grow with the set size $k = |S|$, at different rates.

\begin{definition}[High-value Compact Region Discovery Problem]
Given the set of candidate regions formed from $V_{\mathrm{cand}}$, a scaling parameter $\alpha$, and a trade-off parameter $\beta_0$, an optimal region $S$ is a connected region that maximizes the following objective function:
\begin{equation}
  J_{\alpha,\beta_0}(S) = \left[R(S)-\beta_0|S|^{\alpha-1}D(S)\right],
\label{eq:pj}
\end{equation}
where $\beta_0\geq0$ trades off region value and radial dispersion, and $\alpha\in[0,1]$ adjusts their relative growth rates.
\label{def:prob}
\end{definition}

Note that the region size impacts value, dispersion, and the scaling coefficient.  Moreover, regions of various sizes $k$ may maximize $J_{\alpha,\beta_0}$. Neither the sizes of the regions nor the number of regions are known in advance. 
The {\em High-value Compact Region Discovery Problem} is to find {\em all} non-empty and connected regions that maximize the objective function $J_{\alpha,\beta_0}$ of Equation~\ref{eq:pj}. 
The optimal regions may overlap spatially. 
In Section~\ref{sec:method}, we provide theoretical guidance for choosing $\alpha$ and $\beta_0$.

%\begin{definition}[High-value Compact Region Discovery Problem] Given a set of candidate voxels $V_{\mathrm{cand}}$, a scaling parameter $\alpha$, and a trade-off parameter $\beta_0$, find {\em all} non-empty and connected regions that maximize the objective function $J_{\alpha,\beta_0}$ of Equation~\ref{eq:pj}. \label{def:prob}\end{definition} 

\textbf{Optimization Complexity Analysis.} The problem of Definition~\ref{def:prob} is a set function optimization problem where the goal is to select a subset of voxels that satisfy the spatial connectivity condition and maximize $J_{\alpha,\beta_0}$. The objective of $J_{\alpha,\beta_0}$ is generally neither submodular nor supermodular and need not be monotone. This is due to the region size impacting value, dispersion, as well the scaling coefficient. In this context, there are two caveats to the region discovery problem. First, a fixed-$k$ optimization of $J_{\alpha,\beta_0}$ admits a mixed-integer second-order cone programming (MISOCP) formulation~\cite{benson2013mixed}, while directly optimizing both the region and its size leads to a mixed-integer nonlinear programming (MINLP) formulation~\cite{grossmann2002review}.
Second, while considering spatially connected regions reduces the number of voxel sets to consider, enumerating the candidate regions remains difficult, as counting connected vertex sets is \#P-complete in general~\cite{MaJYZ26}.

In Section~\ref{sec:baseline}, we introduce a surrogate objective for $J_{\alpha,\beta_0}$ that admits a mixed-integer linear programming (MILP) formulation for fixed-$k$ optimization. In Section~\ref{sec:method}, we propose a beam-search-style algorithm, called \textsc{Frontier-CoM}, that uses a physics-inspired metric supporting $O(1)$ incremental updates, called CoM Gain, based on the center-of-mass of a region. In Section~\ref{sec:com-theory}, we show that CoM Gain is a lower bound on the marginal gain of $J_{\alpha,\beta_0}$. That is, when CoM Gain is positive, the marginal gain of $J_{\alpha,\beta_0}$ is also positive and its value is increasing. This allows our algorithm to expand regions appropriately and discover high-value compact regions without knowing their sizes in advance.

%% file: method.tex
\section{CoM-Guided Adaptive Beam Search}
\label{sec:method}

We propose \textsc{Frontier-CoM}, an adaptive region-discovery heuristic for 3D scalar fields, whose steps are shown in Algorithm~\ref{alg:frontier-com}. Algorithm \textsc{Frontier-CoM} is at its core a beam search algorithm that starts from single-voxel regions and greedily grows regions by adding one neighboring voxel at a time. Instead of considering all regions for optimizing function $J_{\alpha,\beta_0}$, we propose to grow regions greedily based on a novel {\em one-step gain} function, namely $g$, and stop growing regions when the gain is negative. 

% The algorithm starts from a set of single-voxel regions with largest values. At each iteration $t$, it selects a subset of regions (the beam width) from the large pool of all grown regions for continuation candidates and expands candidates with neighboring voxels. The selected candidates are regions of arbitrary sizes. This allows the algorithm to explore different region sizes in parallel and search for all optimal regions. To measure optimization gain  from growing a region with a voxel we propose a {\em one-step gain} function, namely $g$, whose nonnegative value guarantees that $J_{\alpha,\beta_0}$ does not decrease (Section~\ref{sec:com-theory}). The growth of a candidate region stops when the  one-step gain $g$ becomes non-positive. At this point, the algorithm outputs that region as an optimal region. 

Recall we are given the voxel set $V$ and a scalar field  $G=(V,E)$, where each voxel corresponds to a node and an edge connects two voxels that share a face in the 3D grid. 
The graph frontier of region $S$, namely $\partial(S)$, is defined as the set of its neighboring voxels:

\begin{equation}
\partial(S)
=
\left\{
v\in V_{\mathrm{cand}}\setminus S:
\exists u\in S,\ \{u,v\}\in E
\right\}.
\label{eq:frontier}
\end{equation}

At each iteration, \textsc{Frontier-CoM} considers a set of candidate regions for expansion.  
Since at each iteration each candidate region is expanded by exactly one of its neighboring voxels, the size of each candidate region $S_t$ is exactly $t$. 
At iteration $t$, the algorithm expands $S_t$ with a voxel in its graph frontier, $v\in\partial(S_t)$.  
Adding $v$ to $S_t$ yields a new region $S_{t+1}=S_t\cup\{v\}$.
By definition of the frontier, there exists some $u\in S_t$ with $\{u,v\}\in E$, so $S_{t+1}$ remains spatially connected.

We represent the spatial center of $S_t$ with the mean of its voxel coordinates: $\operatorname{CoM}(S_t)
= \frac{1}{t}\sum_{u\in S_t}x_u$. After adding a voxel $v$, the CoM can be updated recursively as
 $\operatorname{CoM}(S_{t+1})=[t\operatorname{CoM}(S_t)+x_v]/(t+1)$. 
 We define the {\em CoM displacement} as $\Delta_{\mathrm{CoM}}(S_t,v)=\|\operatorname{CoM}(S_{t+1})-\operatorname{CoM}(S_t)\|_2$. Substituting the recursive update into the definition of $\Delta_{\mathrm{CoM}}(S_t,v)$ yields

\begin{equation}
\Delta_{\mathrm{CoM}}(S_t,v)
=
\frac{
\|x_v-\operatorname{CoM}(S_t)\|_2
}{
t+1
}.
\label{eq:com-disp}
\end{equation}

Intuitively, a candidate voxel closer to the current CoM induces a smaller displacement, whereas a more distant one induces a larger displacement. However, greedily selecting voxels based solely on their values can compromise the geometric compactness of the growing region. To balance signal strength and spatial compactness at each step, we combine voxel value and CoM displacement into a local gain to guide candidate selection. We define the one-step gain for each candidate voxel $v\in\partial(S_t)$ as follows:

\begin{equation}
g(v, S_t) = c_v -
\beta_t\Delta_{\mathrm{CoM}}(S_t,v).
\label{eq:com-gain}
\end{equation}

The first term rewards the voxel value $c_v$, while the second term penalizes the spatial displacement. 
A larger $g(v,S_t)$ gives $v$ higher selection priority
at the current region size, since it provides a higher
lower bound on the marginal gain of $J_{\alpha,\beta_0}$
(Section~\ref{sec:com-theory}).

We now turn our attention to the scaling factor $\beta_t$. At iteration $t$ (where the size of candidate regions is  $t$), we define the spatial-penalty coefficient as $\beta_t=2\beta_0t^\alpha$. %follows. 
%\begin{equation}
%\beta_t=2\beta_0t^\alpha
%\label{eq:beta-schedule}
%\end{equation} 

For a shape-regular 3D region containing $t$ voxels, its linear dimensions scale as $t^{1/3}$. Therefore, by Equation~\eqref{eq:com-disp}, the CoM displacement induced by a frontier voxel decays as $t^{-2/3}$. When using the optimization objective of  Equation~\eqref{eq:pj}, \textsc{Frontier-CoM} compensates for this decay by scaling the spatial penalty with $t^\alpha$, using $\alpha=2/3$ as the reference value in 3D. Note that similar to $\alpha$, parameter $\beta_0$ is fixed before search. The factor $2$ in $\beta_t$ normalizes the spatial penalty at the first growth step. When $t=1$, adding any adjacent voxel induces a CoM displacement of $1/2$. Thus,
$\beta_1\Delta_{\mathrm{CoM}}
=2\beta_0(1/2)
=\beta_0$,
so $\beta_0$ directly controls the spatial penalty at the first growth step. For subsequent steps, $t^\alpha$ can compensate for the decay in CoM displacement as the region grows. 

\eat{For each candidate voxel $v\in\partial(S_t)$, its one-step gain on scalar field $c$ is defined as follows:

\begin{equation}
g_t^c(v\mid S_t)
=
c_v
-
\beta_t\Delta_{\mathrm{CoM}}(S_t,v).
\label{eq:com-gain}
\end{equation}
}

Using the one-step gain of Equation~\eqref{eq:com-gain}, we   define the nonnegative-gain frontier of $S_t$, namely $\partial^+(S_t)$ as the candidate voxels eligible for addition to $S_t$:

\begin{equation}
\partial^+(S_t)
=
\left\{
v\in\partial(S_t):
g(v, S_t)\geq 0
\right\}.
\label{eq:positive-frontier}
\end{equation}

When this set is empty, the search branch terminates, and $S_t$ is retained as a terminal region. 

Let $\mathcal{B}_{t}$ be the beam, which is the set of considered candidates for expansion. 
The algorithm initializes $\mathcal{B}_1$ with singleton  regions constructed of $M_0$ highest-valued voxels in $V_{\mathrm{cand}}$. A larger $M_0$ allows the search to start from more high-valued voxels, encouraging exploration of different regions. 
At each iteration $t$, for each candidate region $S_t\in \mathcal{B}_{t}$, it constructs its graph frontier $\partial(S_t)$ and its nonnegative-gain frontier $\partial^+(S_t)$ (lines 6-7). 
An empty $\partial^+(S_t)$ means that no frontier voxel yields a nonnegative gain. Therefore, we add the region $S_t$ to the result set (lines 8--9).
Otherwise, the algorithm selects up to $M$ voxels from $\partial^+(S_t)$ to expand $S_t$. This will result in up to $M$ new regions generated from $S_t$ that do not decrease the optimization value $J_{\alpha,\beta_0}$ (lines 10--12).
Different growth paths may produce the same candidate regions. Therefore, the algorithm collects all generated candidate regions and deduplicates them by voxel set. 
After deduplication, the top $B$ regions ranked by $J_{\alpha,\beta_0}$ are selected and form a candidate region set $\mathcal{B}_{t+1}$ for the next iteration $t+1$ (line 15). Search stops when the candidate region set is empty or the max iteration step is reached (line 3), excluding regions terminated at the step limit from the result set.

\begin{algorithm}[t]
\caption{\textsc{Frontier-CoM} Adaptive Beam Search}
\label{alg:frontier-com}
\begin{algorithmic}[1]
\Require Graph $G$, candidate voxel set $V_{\mathrm{cand}}$
\Require Parameters $\alpha$, $\beta_0$, number of initial seeds $M_0$, and maximum iteration step $k_{\max}$, beam width $B$ 
\Ensure All result regions, deduplicated by voxel set
%\State Select the $M_0$ voxels with largest $c_v$ from $V$
\State $\mathcal{B}_1\gets$ corresponding singleton regions from the $M_0$ voxels with largest $c_v$ from $V_{\mathrm{cand}}$
\State $\textsc{Results}\gets\emptyset$
\For{$t=1,\ldots,k_{\max}$ or $\mathcal{B}_t=\emptyset$}
  \State $\textsc{Candidates}\gets\emptyset$
  \ForAll{$S_t\in\mathcal{B}_t$}
    \State Construct $\partial(S_t)$; Compute $g(v,S_t)$ for every $v\in\partial(S_t)$
    \State Construct $\partial^+(S_t)$
    \If{$\partial^+(S_t)=\emptyset$}
      \State Add $S_t$ to $\textsc{Results}$
    \Else
     \State Select the top-$M$ voxels in $\partial^+(S_t)$
     \State Add $S_t\cup\{v\}$ to $\textsc{Candidates}$ for each selected voxel
    \EndIf
  \EndFor
  \State $\mathcal{B}_{t+1}\gets$ top-$B$ regions ranked by $J_{\alpha,\beta_0}$ from $\textsc{Candidates}$
\EndFor
\State \Return deduplicated $\textsc{Results}$
\end{algorithmic}
\end{algorithm}

\textbf{Time Complexity.} Let $N=|V_{\mathrm{cand}}|$. Assuming bounded $M$ and
linear-time candidate selection and deduplication, \textsc{Frontier-CoM} runs in $O(N+Bk_{\max}^2)$ time on a 3D grid. Constructing the candidate graph and initializing the search take $O(N)$ time. At each size $t$, the beam contains at most $B$ regions.
Each region evaluates at most $f_t$ frontier voxels (the maximum frontier size at size $t$), with
$O(1)$ time per one-step gain. Each region generates at most
$M$ candidates, and evaluating $J_{\alpha,\beta_0}$ for
each candidate takes $O(t)$ time. Thus, the total cost is
$O(N+B\sum_{t=1}^{k_{\max}}(f_t+M t))$.
Since $f_t=O(t)$ in a 3D grid and $M$ is bounded,
the result follows.

%% file: analysis.tex
\section{Theoretical Analysis}
\label{sec:theory}

\subsection{Data Assumptions}
\label{sec:data-assumptions}

We model the observed 3D scalar field as the sum of a latent field and a noise field. The latent field $\mu$ captures the underlying noise-free spatial structure, where $\mu_v$ is the latent value at voxel $v$; larger values correspond to stronger latent signals of interest. For each candidate voxel $v\in V_{\mathrm{cand}}$, the observed value is $c_v=\mu_v+\varepsilon_v$ with $\mathbb{E}[\varepsilon_v]=0$, where $\varepsilon_v$ denotes the noise at voxel $v$. Let
$\mu=(\mu_v)_{v\in V_{\mathrm{cand}}}$ and
$\varepsilon=(\varepsilon_v)_{v\in V_{\mathrm{cand}}}$
denote the latent and noise fields. The zero-mean condition implies $\mathbb{E}[c_v]=\mu_v$. In the analysis below, $\mu$ is fixed, and all randomness comes from the noise field $\varepsilon$.

We use the Probabilistic Regular Localized-Source (PRLS) assumption to characterize the latent structure and noise. PRLS assumes that the latent field contains at least one target localized source satisfying the conditions below; other local structures may exist outside the target region.

\noindent\textbf{PRLS-1: Connected, geometrically regular target source.}
Assume that the latent field contains a target region
$S^\star \subseteq V_{\mathrm{cand}}$ of size
$k^\star=|S^\star|$.
Let $z^\star\in\mathbb{R}^3$ denote the target center and
$Q^\star\in\mathbb{R}^{3\times3}$ a positive-definite matrix describing its shape.
For each voxel $v\in S^\star$, define its ellipsoidal distance from the target center as
\[
\rho(v)
=
\sqrt{
(x_v-z^\star)^\top
(Q^\star)^{-1}
(x_v-z^\star)
}.
\]
Let $R^\star=\max_{v\in S^\star}\rho(v)$ denote the maximum ellipsoidal radius. For $0<r\leq R^\star$, define the nested target region
\[
S_r^\star=\{v\in S^\star:\rho(v)\leq r\},
\]
and assume that every nonempty $S_r^\star$ is spatially connected.

Let $\lambda_{\max}(Q^\star)$ and $\lambda_{\min}(Q^\star)$ denote the largest and smallest eigenvalues of $Q^\star$. Assume the target shape has bounded anisotropy:
\[
\frac{\lambda_{\max}(Q^\star)}
{\lambda_{\min}(Q^\star)}
\leq \kappa_Q < \infty.
\]
A value $\kappa_Q=1$ corresponds to equal spatial scales in all directions, i.e., a sphere, while larger $\kappa_Q$ permits greater anisotropy.

Let $\delta(S)$ denote the set of exposed voxel faces of $S$. For spherical 3D regions, the boundary size scales as $|S|^{2/3}$. Accordingly, assume that for some $C_{\mathrm{reg}}>0$,
\[
|\delta(S_r^\star)|
\leq
C_{\mathrm{reg}}|S_r^\star|^{2/3}.
\]
Smaller $C_{\mathrm{reg}}$ corresponds to smoother boundaries, while larger values allow greater boundary variation.

\noindent\textbf{PRLS-2: Outward decay of shell-averaged latent values.}
Fix radial boundaries $0=r_0<r_1<\cdots<r_m=R^\star$ defining $m\geq1$ nonempty shells
$L_j=\{v\in S^\star:r_{j-1}<\rho(v)\leq r_j\}$, $1\leq j\leq m$.
Let $\bar{\mu}_j=|L_j|^{-1}\sum_{v\in L_j}\mu_v$ denote the mean latent value in shell $L_j$.
For each $1\leq j<m$, assume a shell-decay margin $\Delta_j^\mu>0$ such that
$\bar{\mu}_j-\bar{\mu}_{j+1}\geq\Delta_j^\mu$.
Thus, the shell-averaged latent value decreases outward. Individual voxels within a shell may vary, and noise can cause local fluctuations in the observed field.

\noindent\textbf{PRLS-3: Noise in search comparisons.} Each search decision can be expressed as a comparison between two scores. For example, the algorithm compares one-step gains of frontier voxels and candidate-region objectives during beam pruning. Let $q$ denote a directed comparison with a prespecified
reference choice and a competing choice, and let
$\mathcal Q$ denote the fixed set of all comparisons
considered in the subsequent analysis. For each $q\in\mathcal{Q}$, let $Z_q$ denote the score of the reference choice minus that of the competing choice on the observed field $c$, so $Z_q>0$ indicates that the reference choice scores higher. Write $Z_q=m_q+\xi_q$, where $\mathbb{E}[\xi_q]=0$, $m_q$ is the corresponding score difference on the latent field $\mu$, and $\xi_q$ is the noise contribution. Noise across voxels may be spatially correlated.

For each $q\in\mathcal{Q}$, assume an effective noise scale $\sigma_q>0$ such that, for all $\tau\geq0$,

\[
\Pr\!\left(|\xi_q|\geq\tau\right)
\leq
2\exp\!\left(
-\frac{\tau^2}{2\sigma_q^2}
\right).
\]
The parameter $\sigma_q$ quantifies the noise scale of comparison $q$. When $m_q>0$, noise reverses the comparison on the event $Z_q\leq0$. Its probability satisfies
\[
\Pr(Z_q\leq0)
=
\Pr(\xi_q\leq-m_q)
\leq
\Pr(|\xi_q|\geq m_q)
\leq
2\exp\!\left(
-\frac{m_q^2}{2\sigma_q^2}
\right).
\]
Thus, a larger latent score difference or a smaller effective noise scale reduces the probability that noise reverses a comparison during search. The subsequent analysis uses this bound to control comparison reversals throughout the search.

\subsection{CoM Gain and Objective Improvement}
\label{sec:com-theory}
Consider a candidate region $S_t$ of size $t$ and a frontier
voxel $v\in\partial(S_t)$. Let $S_{t+1}=S_t\cup\{v\}$.
Adding $v$ shifts the center of $S_t$ by
$\Delta_{\mathrm{CoM}}(S_t,v)$.
For any voxel $u\in S_t$, the triangle inequality gives
\[
\|x_u-\operatorname{CoM}(S_{t+1})\|_2
\leq
\|x_u-\operatorname{CoM}(S_t)\|_2
+\Delta_{\mathrm{CoM}}(S_t,v).
\]
The distance of the newly added voxel to the updated CoM is
\[
\|x_v-\operatorname{CoM}(S_{t+1})\|_2
=t\Delta_{\mathrm{CoM}}(S_t,v).
\]
Therefore, the increase in radial dispersion is bounded by
\begin{equation}
D(S_{t+1})\leq D(S_t)+2t\Delta_{\mathrm{CoM}}(S_t,v).
\label{eq:radial-gain}
\end{equation}
Recall that $\alpha\in[0,1]$. Since $D(S_t)\geq0$ and
$(t+1)^{\alpha-1}\leq t^{\alpha-1}$, Equation
\eqref{eq:radial-gain} yields
\begin{equation}
(t+1)^{\alpha-1}D(S_{t+1})-t^{\alpha-1}D(S_t)
\leq 2t^\alpha\Delta_{\mathrm{CoM}}(S_t,v).
\label{eq:scaled-radial-gain}
\end{equation}
Substituting this bound into the marginal gain of
$J_{\alpha,\beta_0}$, we obtain
\begin{equation}
J_{\alpha,\beta_0}(S_{t+1})-J_{\alpha,\beta_0}(S_t)
\geq c_v-2\beta_0t^\alpha\Delta_{\mathrm{CoM}}(S_t,v)=g(v,S_t).
\label{eq:com-gain-bound}
\end{equation}

Thus, the CoM Gain is a lower bound on the marginal gain of
$J_{\alpha,\beta_0}$. When $g(v,S_t)\geq0$, adding $v$ guarantees
that the objective does not decrease. This provides a theoretical
basis for the nonnegative-gain frontier used in \textsc{Frontier-CoM}.
The bound holds for any connected region and frontier voxel,
independently of the PRLS assumptions.

\subsection{Conditions for Exact Adaptive Stopping}
\label{sec:stopping-theory}

Because the target region $S^\star$ is spatially connected, its voxels can be ordered as $v_1^\dagger,\ldots,v_{k^\star}^\dagger$. Let
$S_t^\dagger=\{v_1^\dagger,\ldots,v_t^\dagger\}$. The ordering can be chosen such that $v_{t+1}^\dagger\in\partial(S_t^\dagger)$ for every $1\leq t<k^\star$. The nested sequence
$S_1^\dagger\subset\cdots\subset S_{k^\star}^\dagger=S^\star$
is called the target growth path, and a search branch that generates these regions successively is called the target branch.

On the latent field $\mu$, the one-step gain of a candidate voxel $v$ is
\[
\bar g^\mu(v,S_t)
=
\mu_v-2\beta_0t^\alpha\Delta_{\mathrm{CoM}}(S_t,v).
\]
The target branch grows until it reaches $S^\star$ and stops there if
\[
\bar g^\mu(v_{t+1}^\dagger,S_t^\dagger)>0
\quad (1\leq t<k^\star),
\qquad
\max_{v\in\partial(S^\star)}
\bar g^\mu(v,S^\star)<0.
\]
For a given $\alpha\in[0,1]$, these conditions are equivalent to
\[
\max_{v\in\partial(S^\star)}
\frac{\mu_v}
{2(k^\star)^\alpha\Delta_{\mathrm{CoM}}(S^\star,v)}
<
\beta_0
<
\min_{1\leq t<k^\star}
\frac{\mu_{v_{t+1}^\dagger}}
{2t^\alpha\Delta_{\mathrm{CoM}}(S_t^\dagger,v_{t+1}^\dagger)}.
\]

The lower endpoint is the minimum penalty required to make all outward gains negative at $S^\star$, while the upper endpoint is the maximum penalty that keeps every target-path gain positive. Any $\beta_0$ strictly between them permits every step along the target path and triggers adaptive stopping at $S^\star$. If the admissible $\beta_0$ intervals for multiple target instances overlap, one hyperparameter setting can support growth and stopping across targets of different sizes.

Let $\mathcal{Q}_{\mathrm{size}}\subseteq\mathcal{Q}$ denote the comparisons required for the target branch to enter and remain in the beam, including the gain comparisons that trigger stopping at $k^\star$. PRLS-3 bounds the probability that noise reverses each comparison. Assume $m_q>0$ for every $q\in\mathcal{Q}_{\mathrm{size}}$. Since failure of the target branch requires at least one of these comparisons to be reversed, the union bound gives

\[
\delta_{\mathrm{size}}
=
\sum_{q\in\mathcal Q_{\mathrm{size}}}
2\exp\!\left(-\frac{m_q^2}{2\sigma_q^2}\right).
\]

\noindent\textbf{Theorem 1 (Exact adaptive stopping).}
Under PRLS-1--PRLS-3, fix $\alpha\in[0,1]$. Assume that $\beta_0$ lies in the nonempty interval above and that $m_q>0$ for every $q\in\mathcal Q_{\mathrm{size}}$. Then

\[
\Pr\!\left(
\begin{array}{c}
\text{the target branch reaches }S^\star\text{ and}\\
\text{stops at size }k^\star
\end{array}
\right)
\geq
1-\delta_{\mathrm{size}}.
\]

\noindent\textbf{Proof.}
When noise reverses none of the comparisons in $\mathcal Q_{\mathrm{size}}$, the target branch enters the search and remains in the beam. Positive gains along the target path permit the branch to reach $S^\star$, where negative frontier gains trigger stopping. By PRLS-3 and the union bound, the probability that at least one comparison in $\mathcal Q_{\mathrm{size}}$ is reversed is at most $\delta_{\mathrm{size}}$. The stated probability bound follows.

%% file: baseline.tex
\section{Size-constrained Region Discovery: A Solver-based Baseline}
\label{sec:baseline}

Recall that optimizing the objective $J_{\alpha,\beta_0}$ for region discovery leads to an MINLP problem because it considers variable-size regions. This makes it computationally difficult to generate a ground truth for evaluation. The fixed-size variant of this problem admits a MISOCP formulation. In this section, we propose an approximate solution for the fixed-size region discovery problem by introducing a surrogate objective function for $J_{\alpha,\beta_0}$ and a greedy algorithm for optimizing it. We establish a theoretical connection between the two objectives. Since varying $\alpha$ and $\beta_0$ may change the optimal region under $J_{\alpha,\beta_0}$, we use a fixed surrogate objective to obtain common references for fixed-size quality evaluation.

Consider the following boundary-penalized surrogate function for evaluating a candidate region $S$ of fixed-size $k$,
\begin{equation}
F(S)=R(S)-\lambda|\delta(S)|.
\label{eq:boundary-objective}
\end{equation}
Here, $\lambda\geq0$ is a trade-off parameter.
This surrogate admits an MILP formulation.
Let $E(S)$ denote the set of internal edges of $S$.
In a 3D six-connected grid, $|\delta(S)|=6k-2|E(S)|$.
We define the corresponding internal-edge objective as 
\begin{equation}
H(S)=F(S)+6\lambda k=R(S)+2\lambda|E(S)|.
\label{eq:internal-edge-objective}
\end{equation}
For fixed $k$, $F$ and $H$ give the same ranking of candidate regions.
Furthermore, since $\lambda,\beta_0\geq0$ and $D(S)\geq0$, we have 
\begin{equation}
H(S)-J_{\alpha,\beta_0}(S)
=2\lambda|E(S)|+\beta_0 k^{\alpha-1}D(S)\geq0.
\label{eq:hj-upper-bound}
\end{equation}
Thus, $H$ provides an upper bound on $J_{\alpha,\beta_0}$. Since $H$ contains only nonnegative voxel-value and internal-edge terms, it is a nonnegative monotone supermodular objective. Each term involves at most two voxels, so maximizing $H$
over connected regions of size $k$ is an $r=2$ instance of the
Connected $k$-Subset Supermodular Maximization (CkSPM)
problem~\cite{chen2025supermodular}. The CkSPM algorithm $\mathsf A$ selects the better solution from Star Exploration (greedy attachment around each vertex) and Removing-Attaching-Merging (density-based vertex removal followed by attachment or component merging)~\cite{chen2025supermodular}. We consider this greedy algorithm as a baseline for the fixed-size region discovery problem.  With $N=|V_{\mathrm{cand}}|$, it achieves an $O(N^{1/2})$ worst-case approximation ratio, improving upon the $O(N^{2/3})$ bound of prior work~\cite{chen2017finding}, and runs in $O(N^4)$ time on a 3D grid~\cite{chen2025supermodular}.
Next, we use this approximation guarantee to analyze \textsc{Frontier-CoM} and compare both methods in Sections~\ref{sec:evaluation} and~\ref{sec:brain-case}.

Consider the CkSPM Greedy algorithm $\mathsf A$. Following up from Section~\ref{sec:theory}, for $1\leq k\leq k^\star$, we further require the target growth path to traverse the PRLS-2 shells $L_1,\ldots, L_m$ in order and, within each shell, add the frontier voxel with the largest latent gain. Let $S_k^\dagger$ denote the region on this path at size $k$. Let $\mathcal{R}_A(k)$ denote all possible outputs of algorithm $\mathsf A$ at size $k$, and write its output on observed field $c$ as $S_A(k):=\mathsf A(k)\in\mathcal{R}_A(k)$. Let $H^\mu$ denote the corresponding internal-edge objective on the latent field $\mu$. For any $T\in\mathcal{R}_A(k)\setminus\{S_k^\dagger\}$, define
$A_T=S_k^\dagger\setminus T$ and $B_T=T\setminus S_k^\dagger$. Since $|T|=|S_k^\dagger|=k$, we have $|A_T|=|B_T|$. PRLS-2 states that the shell means of the latent field decrease with distance. To compare two equal-size regions, we compare the latent values of voxels in $A_T$ and $B_T$. Let $\underline d_\mu(u,v)$ denote a lower bound on $\mu_u-\mu_v$. Over all bijections $\pi: A_T\rightarrow B_T$, define the lower bound on the total latent advantage:
\[
\underline V_\mu(S_k^\dagger,T)
=
\max_{\substack{\pi:A_T\rightarrow B_T\\\pi\ \mathrm{bijective}}}
\sum_{u\in A_T}
\underline d_\mu(u,\pi(u)). 
\]
Objective $H^\mu$ contains voxel-value and internal-edge terms. The values of voxels shared by the two regions cancel, giving
\[
\begin{aligned}
H^\mu(S_k^\dagger)-H^\mu(T)
&=
\sum_{u\in A_T}\mu_u-
\sum_{v\in B_T}\mu_v
+2\lambda\bigl(|E(S_k^\dagger)|-|E(T)|\bigr)\\
&\geq
\underline V_\mu(S_k^\dagger,T)
+2\lambda\bigl(|E(S_k^\dagger)|-|E(T)|\bigr)
=:B_{k,T}^{\mathrm{base}}.
\end{aligned}
\]

Define the worst-case objective-gap lower bound as
$
\gamma_k^{\mathrm{base}}
=
\min_{T\in\mathcal R_A(k)\setminus\{S_k^\dagger\}}
B_{k,T}^{\mathrm{base}}.
$ The condition $\gamma_k^{\mathrm{base}}>0$ guarantees that $S_k^\dagger$ has a higher latent objective value than any region that $\mathsf A$ can return at size $k$. Let $\mathcal Q_k^{\mathrm{base}}\subseteq\mathcal Q$ denote the corresponding $H$ score comparisons, and define $\mathcal Q_k^{\mathrm{perf}}=\mathcal Q_{\mathrm{size}}\cup\mathcal Q_k^{\mathrm{base}}$. If $m_q>0$ for every $q\in\mathcal Q_k^{\mathrm{perf}}$, PRLS-3 and the union bound give

\[
\delta_k^{\mathrm{perf}}
=
\sum_{q\in\mathcal Q_k^{\mathrm{perf}}}
2\exp\!\left(-\frac{m_q^2}{2\sigma_q^2}\right).
\]

Let $\mathcal F_k$ denote the set of all connected candidate regions of size $k$, and let $S_{\mathrm{FCoM}}(k)$ denote the region returned by \textsc{Frontier-CoM} at size $k$ with the highest $J_{\alpha,\beta_0}$.
Define $\operatorname{OPT}_{H}(k)=\max_{S\in\mathcal F_k}H(S)$
and $\operatorname{OPT}_J(k)=\max_{S\in\mathcal F_k}J_{\alpha,\beta_0}(S)$.
By Equation~\eqref{eq:hj-upper-bound},
$\operatorname{OPT}_J(k)\leq\operatorname{OPT}_{H}(k)$.
Let $\varepsilon_k=H(S_k^\dagger)-J_{\alpha,\beta_0}(S_k^\dagger)\geq0$,
and let $C>0$ denote the constant in the CkSPM Greedy guarantee. We now establish a probabilistic bound on the fixed-size objective gap of \textsc{Frontier-CoM} under $J_{\alpha,\beta_0}$ using the surrogate optimum.

\noindent\textbf{Theorem 2 (Fixed-size approximation guarantee).}
Fix $1\leq k\leq k^\star$ under the assumptions of Theorem~1
and the target-path construction above.
If $\gamma_k^{\mathrm{base}}>0$ and $m_q>0$ for every
$q\in\mathcal Q_k^{\mathrm{perf}}$, then

\[
\Pr\!\left(
\begin{gathered}
\operatorname{OPT}_J(k)
-J_{\alpha,\beta_0}(S_{\mathrm{FCoM}}(k))\\
\leq
\left(1-\frac{1}{C\sqrt N}\right)
\operatorname{OPT}_{H}(k)
+\varepsilon_k
\end{gathered}
\right)
\geq 1-\delta_k^{\mathrm{perf}}.
\]

\noindent\textbf{Proof.}
When noise reverses none of the comparisons in $\mathcal Q_k^{\mathrm{perf}}$, the comparisons in $\mathcal Q_{\mathrm{size}}$ ensure that $S_k^\dagger\in\mathcal B_k$, while those in $\mathcal Q_k^{\mathrm{base}}$ ensure that $H(S_k^\dagger)\geq H(S_A(k))$.
Since \textsc{Frontier-CoM} selects the region with the highest $J_{\alpha,\beta_0}$ from $\mathcal B_k$, we have $J_{\alpha,\beta_0}(S_{\mathrm{FCoM}}(k))
\geq J_{\alpha,\beta_0}(S_k^\dagger)
=H(S_k^\dagger)-\varepsilon_k
\geq H(S_A(k))-\varepsilon_k
\geq \frac{\operatorname{OPT}_{H}(k)}{C\sqrt N}-\varepsilon_k$.
Together with $\operatorname{OPT}_J(k)\leq\operatorname{OPT}_{H}(k)$, this gives the stated objective-gap bound.
By PRLS-3 and the union bound, the probability that any comparison in $\mathcal Q_k^{\mathrm{perf}}$ is reversed is at most $\delta_k^{\mathrm{perf}}$.
The stated probability bound follows.

%% file: evaluation.tex
\section{Evaluation on Synthetic Data}
\label{sec:evaluation}

We perform targeted analyses for the following research questions. 
\textbf{RQ1}. How does \textsc{Frontier-CoM} choose hyperparameters $\alpha$ and $\beta_0$? %How sensitive \textsc{Frontier-CoM} is to the choice of $\alpha$ and $\beta_0$? 
(Section~\ref{sec:adaptive-evaluation} and~\ref{sec:fixed-quality}) 
\textbf{RQ2}. Can \textsc{Frontier-CoM} determine the size of optimal regions? (Section~\ref{sec:adaptive-evaluation}) \textbf{RQ3}. How does \textsc{Frontier-CoM} compare to the baselines of Section~\ref{sec:baseline} in terms of the quality of discovered regions? (Section~\ref{sec:fixed-quality}) \textbf{RQ4}. How does the scalability and efficiency of \textsc{Frontier-CoM}  compare to baselines? (Section~\ref{sec:runtime}) \textbf{RQ5}. How does \textsc{Frontier-CoM} perform on real data? (Section~\ref{sec:brain-case}) To answer \textbf{RQ1-4}, we curated a synthetic benchmark which allows us to compute the ground truth and have controlled experiments for scalability and hyperparameter tuning. For \textbf{RQ5}, we use an fMRI brain dataset for a use case analysis. 

\noindent\textbf{Baselines.}
While our problem is similar to package queries in the sense of selecting subsets of tuples, existing evaluation methods such as PaQL and SketchRefine~\cite{brucato2018package}, and Progressive Shading~\cite{mai2023scaling} focus on linear aggregates and do not directly support our nonlinear objective under spatial connectivity constraints. Instead, we use three baselines from Section~\ref{sec:baseline}: MILP with the open-source solver SCIP~\cite{hojny2025scip} and the commercial solver \textsc{Gurobi}~\cite{gurobi}, and CkSPM Greedy, which we call \textsc{Greedy}.
 For \textbf{RQ2}, we show that \textsc{Frontier-CoM} is effective in finding the correct region size. With that evidence, to show the accuracy of discovered regions, we compare \textsc{Frontier-CoM} with  the solution of fixed-size region discovery problem of Section~\ref{sec:baseline}, as the baseline. Recall this baseline casts the problem to an MILP problem that aims to directly maximize the objective in Equation~\eqref{eq:boundary-objective}. For each candidate voxel $v$, a binary variable $b_v$ indicates whether $v$ is selected, with $\sum_{v\in V_{\mathrm{cand}}} b_v=k$ enforcing the region size. The value term is $\sum_{v\in V_{\mathrm{cand}}} c_vb_v$, and the boundary term $|\delta(S)|$ counts exposed voxel faces. To enforce spatial connectivity, one selected voxel serves as the root and sends $k-1$ units of flow, while every other selected voxel receives one net unit. Flow can traverse only edges between selected voxels. Both solvers use the same formulation.

\noindent\textbf{Experimental Environment.}
All experiments run on a Linux server with two Intel Xeon Gold 5218 2.30 GHz CPUs. The server has 32 physical cores, 64 hardware threads, and 1 TiB of memory.

\eat{We evaluate \textsc{Frontier-CoM} on synthetic data with planted target regions and verifiable global optima. We first test whether adaptive search stops near the target size specified by the generator. Given the target size, we then compare the discovered region with the planted target region and its $F$ value with the MIP optimum (Equation~\eqref{eq:boundary-objective}). The experiments evaluate adaptive size selection, region-selection quality, and scalability.
}

\subsection{Synthetic Benchmark}
\label{sec:synthetic-setup}

To model the localized spatial structures described in Section~\ref{sec:intro}, we build a 3D scalar-field simulator to generate instances for our synthetic benchmark \emph{CompactRegionBench}, each containing a planted target region (ground truth). This allows us to compare the size of discovered region with the size of planted target region and its objective value $F$ with the MILP optimum (Equation~\eqref{eq:boundary-objective}). 

\noindent\textbf{Data Simulator.} Each instance contains one target region and several competing regions, collectively called local regions. The competing regions are designed such that they have the same size as the target region but have slightly lower objective function values than the target. 
To generate a local region, the simulator randomly chooses its center and ellipsoidal scales along the three dimensions, and then selects voxels near the center. 
Disconnected regions or those overlapping an existing local region are discarded and regenerated. Within each local region, voxel values generally decrease with distance from the center. These values are then uniformly rescaled to attain a prescribed mean. The mean of the target region is one, whereas the mean of the competing regions varies, depending on the difficulty level of a region. 
To simulate real data, the simulator further adds a background field and interference. 
The background field is generated by superimposing multiple randomly placed 3D Gaussian functions, producing smooth large-scale spatial variation. Interference consists of halos and bridges. A halo assigns elevated values to voxels immediately outside a local region boundary, with values gradually decreasing with distance from the region to create a transition to the surrounding background. A bridge forms a narrow, high-value band between the target region and a competitor with a similar objective value, simulating connectivity between regions. 
During data simulation, a voxel may be assigned different values depending on what component it is a part of. 
Let $c^{\mathrm{tar}}$, $c^{\mathrm{cmp}}$, $c^{\mathrm{bg}}$, and $c^{\mathrm{tr}}$ denote the values generated by the target region, competing regions, background, and transition interference, respectively. To compute the final scalar value of a voxel, the simulator takes the maximum component value at each voxel: $c_v=\max\{c_v^{\mathrm{tar}},c_v^{\mathrm{cmp}},c_v^{\mathrm{bg}},c_v^{\mathrm{tr}}\}$.

\noindent\textbf{Difficulty Level.} The difficulty of a generated problem instance depends on how close the objective value of its local regions are to that of the target region, as well as the background field and interference. 
Let $S^\star$ denote the target region and $C_1,\ldots,C_m$ its $m$ competing regions. 
Together they form the candidate region set of $\mathcal{P}=\{S^\star,C_1,\ldots,C_m\}$.  
We compute the surrogate objective of $F$ for each region on the final scalar field and denote the ranked regions by $P^{(1)},P^{(2)},\ldots$, with $P^{(1)}=S^\star$. 
We fix $\lambda=0.1$ for $F$ in all synthetic experiments.
The difficulty of a generated instance depends on how close the high-ranked regions are in terms of objective value. 
We define the relative gap between the target and the region ranked $j$th overall as $g_j=\frac{F(P^{(1)})-F(P^{(j)})}{|F(P^{(1)})|}$. 
\eat{
\begin{equation}
g_j=
\frac{
F(P^{(1)})-F(P^{(j)})
}{
|F(P^{(1)})|
}.
\label{eq:profile-gap}
\end{equation}
}
A smaller $g_j$ indicates an objective value closer to that of the target. In particular, $g_2$ measures the gap to the strongest competitor. We also consider  the mid-rank $g_5$ that indicates whether several competitors have objective values close to the target. 
In addition to objective gap, we consider background field and interference for evaluating difficulty. 
Let $s_{\mathrm{bg}}$ be background Gaussian amplitude scale and $r_{\mathrm{halo}}$, and $r_{\mathrm{bridge}}$ be the halo and bridge maxima. 
%Parameters $s_{\mathrm{bg}}$, $r_{\mathrm{halo}}$, and $r_{\mathrm{bridge}}$ are defined relative to the target-region mean. The first controls the background Gaussian amplitude scale, while the latter two specify the halo and bridge maxima. 
Since the target-region mean is one, these parameters directly determine the corresponding amplitudes. Table~\ref{tab:synthetic-difficulty} defines three difficulty levels (Hard, Medium, and Easy) based on the number of competitors, the gap criteria, and the ranges of background and interference parameters. 

\begin{table}[tb]
  \centering
  \caption{CompactRegionBench difficulty settings.}
  \label{tab:synthetic-difficulty}
  \small
  \begin{tabular}{@{}lccc@{}}
  \toprule
  Difficulty & Easy & Medium & Hard \\
  \midrule
  Competitors & 1 & 5 & 10 \\
  Required gap $g_2$ & $[0.15,0.30]$ & $[0.08,0.15]$ & $[0.03,0.08]$ \\
  Required gap $g_5$ & -- & $\geq0.15$ & $\leq0.08$ \\
  Background $s_{\mathrm{bg}}$ & $[0.25,0.40]$ & $[0.30,0.50]$ & $[0.40,0.60]$ \\
  Halo $r_{\mathrm{halo}}$ & $[0.45,0.60]$ & $[0.55,0.75]$ & $[0.65,0.85]$ \\
  Bridge $r_{\mathrm{bridge}}$ & -- & $[0.35,0.55]$ & $[0.50,0.75]$ \\
  \bottomrule
  \end{tabular}
\end{table}

\sloppy{\noindent\textbf{Benchmark Construction.} We organize CompactRegionBench along two dimensions. The first fixes the target size  $k^\star=10$ and varies the voxel count $|V|\in\{1000,1500,2000,2500,3000\}$. For $|V|\leq2500$, all three difficulty levels are included; for $|V|=3000$, only Easy and Medium are included. The second fixes $|V|=2000$ and varies the target size over $k^\star\in\{10,15,20,25,30,35,40\}$. All three difficulty levels are included for $k^\star\leq25$, Easy and Medium for $k^\star\in\{30,35\}$, and only Easy for $k^\star=40$. Easy instances are also included for $|V|\in\{1000,1500\}$ and $k^\star\in\{20,30,40\}$. For each setting, the simulator generates instances using different random seeds. Candidate instances are first screened for region size and spatial connectivity and then against the difficulty criteria; qualifying instances undergo the MILP validation described below. We retain 30 validated instances per setting, yielding 1020 distinct instances.
}

\noindent\textbf{Benchmark Audit.} Since adding competitors, background, and interference may increase voxel values unevenly across the field and change the ranking of candidate regions, we add an audit step to verify the optimality of the planted target at its specified size under Equation~\eqref{eq:boundary-objective}. During instance generation, the MILP solver searches the full synthetic scalar field for a globally optimal region of a specified size. We use the open-source solver \textsc{SCIP} and the commercial solver \textsc{Gurobi} as auditing solvers.  An instance is retained only if the global optimality of the discovered region by both solvers is certified as the planted target region and the returned voxel set exactly matches the planted target. Even with the fixed-size MILP surrogate, validation can take longer and yield lower pass rates as voxel counts, region sizes, or difficulty levels increase. For Hard settings with $|V|=2000$ and $k^\star\geq30$, none of $1,000$ instance-generation attempts passed MILP validation, even with a four-hour time limit per validation.

\subsection{Adaptive Region Size Selection}
\label{sec:adaptive-evaluation}

\textbf{RQ2} investigates whether \textsc{Frontier-CoM} can automatically determine its stopping size without knowing the target size. To reduce ambiguity in matching discovered regions to planted targets, we use Easy instances from CompactRegionBench, which contain fewer competing regions and weaker spatial interference. We consider $|V|\in\{1000,1500,2000\}$ and $k^\star\in\{10,20,30,40\}$. Each $(|V|,k^\star)$ group contains 30 instances, of which 20 are randomly assigned to hyperparameter tuning for \textbf{RQ1}, and the remaining 10 are reserved for final testing of \textbf{RQ2}.

\noindent\textbf{Hyperparameter Tuning.} Objective functions of Equations~\eqref{eq:pj} and~\eqref{eq:com-gain} involve  hyperparameters $\alpha$ and $\beta_0$. For each voxel count $|V|$, we seek one shared hyperparameter setting that achieves high target recovery across different target sizes. Recall that the scale analysis in Section~\ref{sec:method} gives $\alpha=2/3$ as the reference value for spherical 3D regions, so the search range for $\alpha$ covers values around and on both sides of this reference. With $\beta_t=2\beta_0t^\alpha$, $\beta_0$ directly represents the base spatial penalty at the first growth step. Since Section~\ref{sec:synthetic-setup} sets the target-region mean to one, the $\beta_0$ range covers penalties well below, near, and slightly above this scale. For hyperparameter tuning, we perform a grid search over $\alpha\in\{0.50,\allowbreak0.55,\allowbreak0.60,\allowbreak0.65,\allowbreak2/3,\allowbreak0.70,\allowbreak0.75,\allowbreak0.80,\allowbreak0.90\}$ and $\beta_0\in\{0.05,\allowbreak0.10,\allowbreak0.20,\allowbreak0.30,\allowbreak0.40,\allowbreak0.60,\allowbreak0.80,\allowbreak1.00,\allowbreak1.20\}$. Their Cartesian product yields $81$ hyperparameter combinations. We initialize with $M_0=20$, and generate at most $M=2$ next-layer regions from each candidate. The beam width is $B=100$, and the maximum search size is $k_{\max}=120$. 
%We seek one shared hyperparameter setting that achieves high target recovery across different target sizes. 
For tuning instance $i$ and hyperparameter setting $\theta=(\alpha,\beta_0)$, we select the terminal region with the highest $J_{\alpha,\beta_0}$ value as the representative region $S_i^{\mathrm{rep}}(\theta)$. Note that \textsc{Frontier-CoM} may return multiple regions. Since the representative region may differ from planted target $S_i^\star$ in both size and location, we use Jaccard similarity (IoU) to evaluate target recovery. We compute $z_i(\theta)=|S_i^{\mathrm{rep}}(\theta)\cap S_i^\star|/|S_i^{\mathrm{rep}}(\theta)\cup S_i^\star|$. Let $\mathcal{I}_k$ denote the $20$ tuning instances with target size $k$ for a given $|V|$. We define the tuning score of $\theta$ as $A(\theta)=\frac{1}{4}\sum_{k\in\{10,20,30,40\}}\left(\frac{1}{20}\sum_{i\in\mathcal{I}_k}z_i(\theta)\right)$. The setting $\alpha=2/3$ and $\beta_0=0.6$ achieves the highest tuning score for all $|V|\in\{1000,1500,2000\}$. We use it for all 120 test instances.
\eat{\begin{equation}
A(\theta)
=
\frac{1}{4}
\sum_{k\in\{10,20,30,40\}}
\left(
\frac{1}{20}
\sum_{i\in\mathcal{I}_k}z_i(\theta)
\right).
\label{eq:adaptive-tuning-score}
\end{equation}
}

\begin{figure*}[t]
  \centering
  \includegraphics[width=\textwidth,trim=7bp 8bp 6bp 7bp,clip]{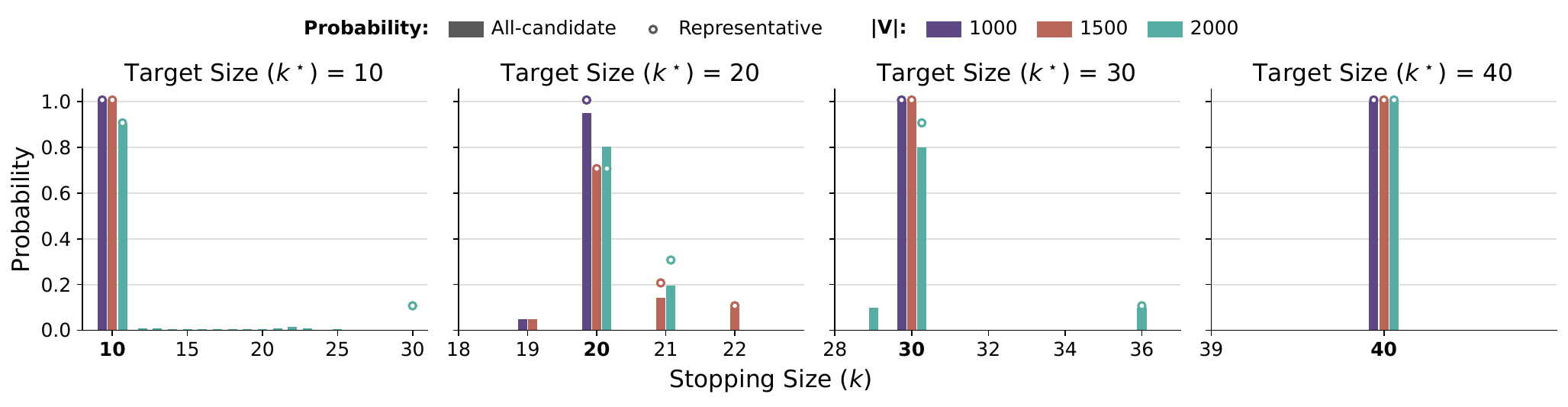}
  \caption{Adaptive stopping-size distributions across ten test cases
per $(|V|, k^\star)$: all target-aligned terminal regions
(bars) and one representative region per test case (circles),
selected by the highest $J_{\alpha,\beta_0}$.
Bold x-axis labels mark the target sizes $k^\star$. Both distributions peak at the target sizes.}
    \Description{Stopping-size probability distributions for four target
    region sizes, shown for all target-aligned terminal regions and for
    one representative terminal region per test case.}
    \label{fig:adaptive-stopping-distribution}
\end{figure*}

\noindent\textbf{Accuracy of Discovered Region Sizes.} The goal of this experiment is to determine to what extent \textsc{Frontier-CoM} yields region sizes that concentrate around the size $k^\star$ of the corresponding planted region (ground truth in the benchmark). 
To identify terminal regions associated with the planted target, we compare each terminal region $S$ with every  region $D$ using the overlap coefficient $\operatorname{OC}(S,D)=|S\cap D|/\min(|S|,|D|)$. A terminal region is classified as target-aligned if its overlap with the target is at least $0.5$ and greater than its overlap with any competing region. Under this criterion, $61.2\%$, $48.9\%$, and $77.1\%$ of terminal regions are target-aligned for $|V|=1000,1500,2000$.
For test instance $i$ with $n_i$ target-aligned regions, each region receives weight $1/(10n_i)$, so each instance contributes equally. 
Figure~\ref{fig:adaptive-stopping-distribution} shows the resulting all-candidate stopping-size distributions and those of the representative regions.
For representative regions, exact stopping occurs in $112/120$ test instances. Table~\ref{tab:adaptive-iou} reports the corresponding IoUs with the target regions.
These results highlight two points. First, one shared hyperparameter setting performs consistently across voxel counts and target sizes. Second, \textsc{Frontier-CoM} yields stopping sizes concentrated near the corresponding target region sizes.  

\begin{table}[t]
    \centering
    \caption{IoUs with target regions (mean $\pm$ SD).
    }
    \label{tab:adaptive-iou}
    \small
    \setlength{\tabcolsep}{1.5pt}
    \begin{tabular}{@{}ccccccc@{}}
        \toprule
        & \multicolumn{2}{c}{$|V|=1000$}
        & \multicolumn{2}{c}{$|V|=1500$}
        & \multicolumn{2}{c}{$|V|=2000$} \\
        \cmidrule(lr){2-3}
        \cmidrule(lr){4-5}
        \cmidrule(lr){6-7}
        $k^\star$ & All & Rep. & All & Rep. & All & Rep. \\
        \midrule
        10 & $1.00\!\pm\!0.00$ & $1.00\!\pm\!0.00$
           & $1.00\!\pm\!0.00$ & $1.00\!\pm\!0.00$
           & $0.96\!\pm\!0.15$ & $0.93\!\pm\!0.21$ \\
        20 & $1.00\!\pm\!0.01$ & $1.00\!\pm\!0.00$
           & $0.98\!\pm\!0.03$ & $0.98\!\pm\!0.03$
           & $0.99\!\pm\!0.02$ & $0.99\!\pm\!0.02$ \\
        30 & $1.00\!\pm\!0.00$ & $1.00\!\pm\!0.00$
           & $1.00\!\pm\!0.00$ & $1.00\!\pm\!0.00$
           & $0.98\!\pm\!0.05$ & $0.98\!\pm\!0.05$ \\
        40 & $1.00\!\pm\!0.00$ & $1.00\!\pm\!0.00$
           & $1.00\!\pm\!0.00$ & $1.00\!\pm\!0.00$
           & $1.00\!\pm\!0.00$ & $1.00\!\pm\!0.00$ \\
        \bottomrule
    \end{tabular}
\end{table}

\begin{figure}[t]
  \centering
  \includegraphics[width=\columnwidth]{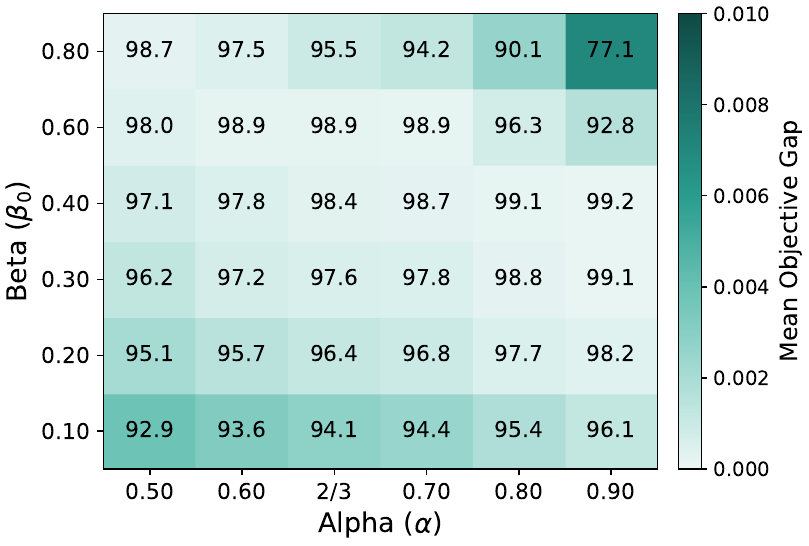}
  \caption{Sensitivity to $\alpha$ and $\beta_0$ in fixed-size discovery: exact target-region match rates (numbers, \%) and mean objective gaps (colors; lower is better).}
  \Description{Parameter grid showing exact target-region match rates and mean objective gaps for combinations of alpha and beta zero.}
  \label{fig:fixed-size-quality}
\end{figure}

\begin{figure*}[t]
  \centering
  \includegraphics[width=0.92\textwidth]{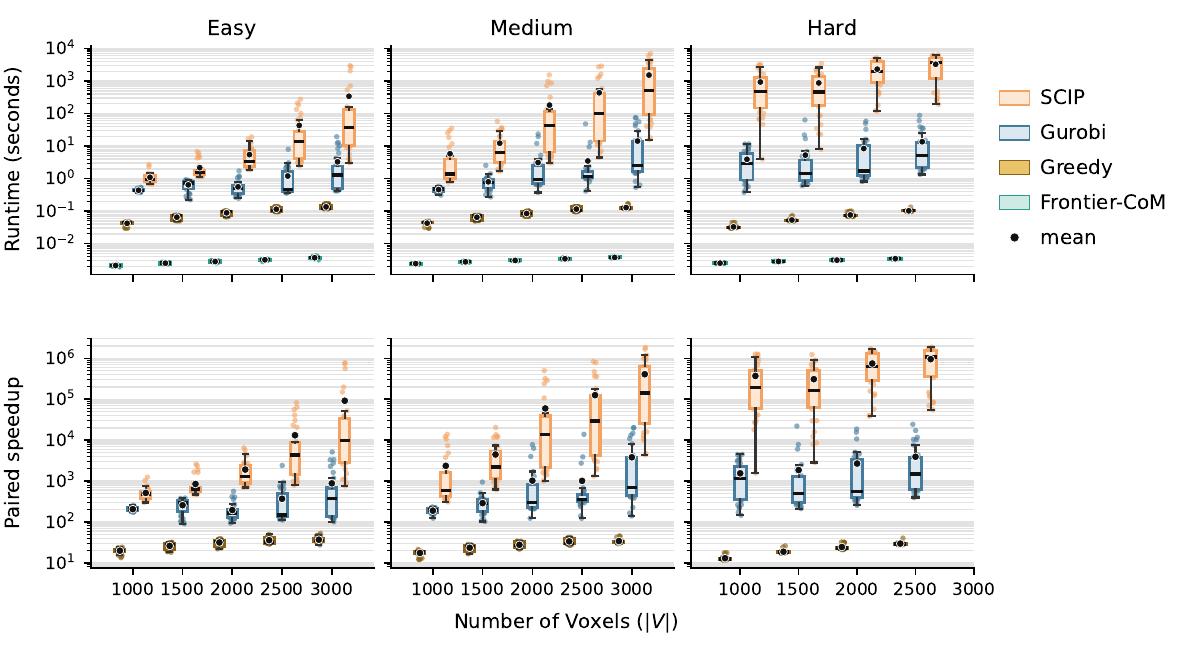}
  \caption{Scaling with voxel count at fixed region size $k=10$: runtime (top) and speedups of \textsc{Frontier-CoM} over \textsc{SCIP}, \textsc{Gurobi}, and \textsc{Greedy} (bottom) across three difficulty levels. Low variability yields flat boxplots for \textsc{Greedy} and \textsc{Frontier-CoM}.}
  \Description{Runtime and paired speedup distributions as the voxel count increases across three instance difficulties.}
  \label{fig:runtime-scaling-v}
\end{figure*}

\begin{figure*}[t]
  \centering
    \includegraphics[width=0.92\textwidth]{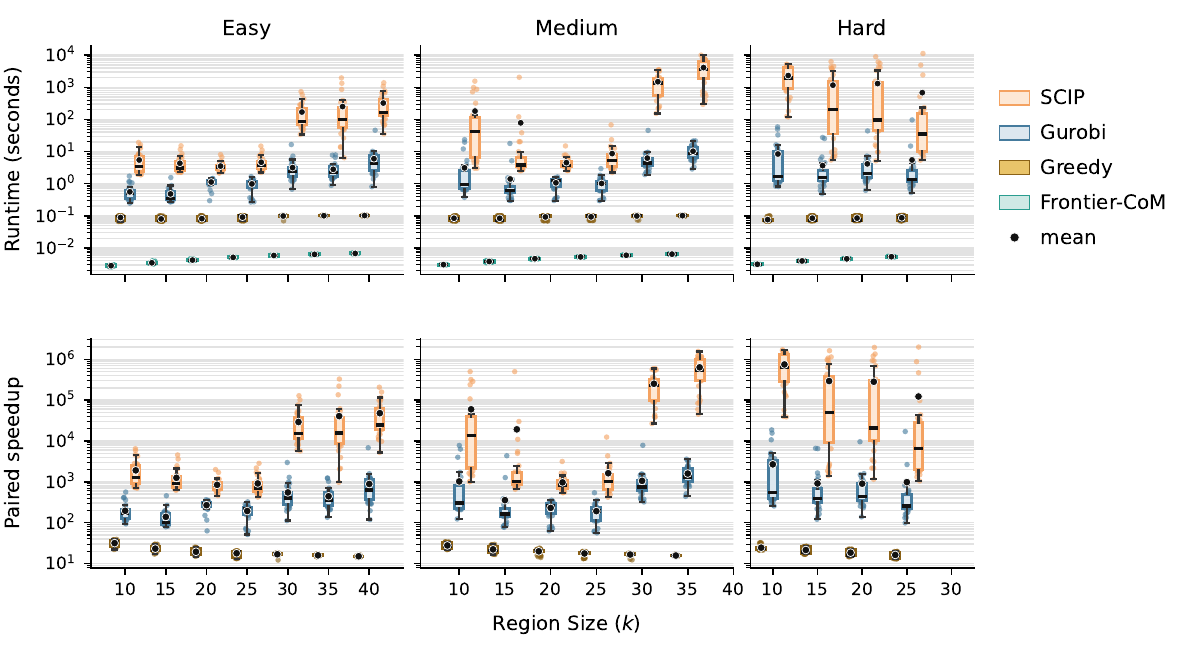}
 \caption{Scaling with region size at fixed voxel count $|V|=2000$: runtime (top) and speedups of \textsc{Frontier-CoM} over \textsc{SCIP}, \textsc{Gurobi}, and \textsc{Greedy} (bottom) across three difficulty levels. Low variability yields flat boxplots for \textsc{Greedy} and \textsc{Frontier-CoM}.}
  \Description{Runtime and paired speedup distributions as region size increases across three instance difficulties.}
  \label{fig:runtime-scaling-k}
\end{figure*}

\subsection{Quality of Discovered Regions}
\label{sec:fixed-quality}

The results of \textbf{RQ2} demonstrate the ability of \textsc{Frontier-CoM} to recover target region sizes.
Consequently, \textbf{RQ3} investigates to what extent \textsc{Frontier-CoM} discovers the optimal regions at fixed sizes. 
This experiment uses all $1020$ instances from CompactRegionBench. 
Since the baselines require a fixed size, \textsc{Frontier-CoM} grows regions until $k=k^\star$ regardless of the one-step gain's sign. 
For fixed-size evaluation, we select the region with the highest
$J_{\alpha,\beta_0}$ in the final beam as the representative result. 
To show the full picture, we report our results across a full range of hyperparameters $\alpha$ and $\beta_0$, compacted in a $6\times6$ subgrid from the search range in Section~\ref{sec:adaptive-evaluation}, as shown in Figure~\ref{fig:fixed-size-quality}.  
%To evaluate hyperparameter sensitivity across all instances, we select a compact $6\times6$ subgrid from the search range in Section~\ref{sec:adaptive-evaluation}. 
The subgrid retains the theoretical reference $\alpha=2/3$ and the tuning-selected setting $(\alpha, \beta_0)=(2/3,0.6)$ while covering lower and higher parameter values. 
%: $\alpha\in\{0.50,\allowbreak0.60,\allowbreak2/3,\allowbreak0.70,\allowbreak0.80,\allowbreak0.90\}$ and $\beta_0\in\{0.10,\allowbreak0.20,\allowbreak0.30,\allowbreak0.40,\allowbreak0.60,\allowbreak0.80\}$.
Each hyperparameter setting is evaluated on all $1020$ problem instances of the benchmark, totaling $36\times1020=36{,}720$ searches. 
For instance $i$ and hyperparameter setting $\theta=(\alpha,\beta_0)$, let $S_i^\star$ denote the globally optimal region defined in the benchmark 
%obtained by  MIP 
and $\widehat S_i(\theta)$ the representative region selected from the final \textsc{Frontier-CoM} beam. Define the relative objective gap as $\operatorname{Gap}_i(\theta)=\bigl[F(S_i^\star)-F(\widehat S_i(\theta))\bigr]/|F(S_i^\star)|$. When the representative region contains the same voxels as $S_i^\star$, we record an exact region match. In Figure~\ref{fig:fixed-size-quality}, each cell reports the exact-match rate over all $1020$ instances, while the background color indicates the mean objective gap.

Figure~\ref{fig:fixed-size-quality} shows that \textsc{Frontier-CoM}  achieves high exact-match rates across a broad range of hyperparameters. Among the $36$ settings, $28$ achieve an exact-match rate above $95\%$. The hyperparameters of Section~\ref{sec:adaptive-evaluation}, $(\alpha,\beta_0)=(2/3,0.6)$, achieve an exact-match rate of $98.9\%$, while CkSPM \textsc{Greedy} achieves $97.3\%$. However, when $\alpha$ and $\beta_0$ are both large, the stronger spatial penalty in the one-step gain favors candidate voxels with smaller CoM displacement over those with higher voxel values. Although in this experiment, search continues to $k^\star$, these expansion choices and beam pruning may discard paths leading to the target region. 

Overall, \textsc{Frontier-CoM} maintains stable fixed-size solution quality across a broad range of hyperparameters. The shared setting selected in Section~\ref{sec:adaptive-evaluation} recovers the target regions in most instances across different voxel counts, target sizes, and difficulty levels. These instances share similar local latent structures and interference mechanisms, indicating that one hyperparameter setting can be reused across instances with such structures. 
These results together with the size selection results of Section~\ref{sec:adaptive-evaluation} highlight the ability of \textsc{Frontier-CoM} to discover highly accurate regions. 

\subsection{Runtime and Scalability}
\label{sec:runtime}

\textbf{RQ4} compares the runtime and scalability  of \textsc{Frontier-CoM} with baselines 
along two dimensions: voxel count $|V|$ and target region size $k$. For this set of experiments, \textsc{Frontier-CoM} uses the tuned hyperparameters of  $\alpha=2/3$ and $\beta_0=0.6$. 
For each tested region size $k$, \textsc{Frontier-CoM} continues search until size $k$ even when the one-step gain is negative, and the region with the highest $J_{\alpha,\beta_0}$ in the final beam is selected as the representative result. 
%selected in Section~\ref{sec:adaptive-evaluation} and follows the fixed-size search procedure in Section~\ref{sec:fixed-quality}: search continues until size $k$ even when the one-step gain is negative, and the region with the highest $J_{\alpha,\beta_0}$ in the final beam is selected as the representative result.
Figures~\ref{fig:runtime-scaling-v} and~\ref{fig:runtime-scaling-k} show runtime and speedup across voxel counts and region sizes, respectively, for three difficulty levels. For each CompactRegionBench instance, we report the median runtime of \textsc{Frontier-CoM} over five runs as its solve time. 
%run \textsc{Frontier-CoM} five times and use the median runtime as its solve time. 

For baselines, we use solver-reported times from \textsc{Gurobi} and \textsc{SCIP}. Let $T_i^{\mathrm{solver}}$ and $T_i^{\mathrm{FCoM}}$ denote the solve times of a baseline solver and \textsc{Frontier-CoM} on the same instance $i$. For each setting, we report median solve times and the median paired speedup for each baseline solver, computed as $\operatorname{median}(T_i^{\mathrm{solver}}/T_i^{\mathrm{FCoM}})$.

%Figures~\ref{fig:runtime-scaling-v} and~\ref{fig:runtime-scaling-k} show the full instance-level distributions.

\noindent\textbf{Scaling with Voxel Count.} This experiment fixes $k=10$ and varies the number of voxels $|V|$. Figure~\ref{fig:runtime-scaling-v} reports solve-time statistics grouped by voxel count and difficulty in the top row, and paired speedups against baselines in the bottom row. 
%As $|V|$ increases from $1000$ to $3000$, the runtimes of \textsc{Frontier-CoM} across settings rise from $2.17$ to $3.75$ ms. The corresponding medians range from $0.43$ to $5.20$ s for Gurobi and from $0.96$ to $3721.50$ s for \textsc{SCIP}. 
Both MILP solvers become slower overall as the number of voxels increases, with runtimes spanning several orders of magnitude. Hard settings show some fluctuations but retain an overall upward trend. With $k$ fixed, \textsc{Frontier-CoM} uses the same number of expansion steps and the same search parameters, so increasing the number of voxels primarily raises candidate-graph construction and initialization costs. The MILP solvers search increasingly large candidate domains and certify global optimality, while their branch-and-bound search is also sensitive to competing-region structure. Across all voxel counts and difficulty levels, the median paired speedup ranges from $481\times$ to $1.08\times10^6\times$ over \textsc{SCIP}, from $148\times$ to $1501\times$ over \textsc{Gurobi}, and from $12.6\times$ to $35.0\times$ over \textsc{Greedy}. Speedups over all three baselines generally increase with voxel count and are most pronounced in difficult MILP settings.

\noindent\textbf{Scaling with Region Size.} This experiment fixes the voxel count $|V|=2000$ and varies  region size $k$. Figure~\ref{fig:runtime-scaling-k} reports solve-time statistics grouped by $k$ and difficulty in the top row, and paired speedups against baselines in the bottom row. 
%As region size increases from 10 to 40, \textsc{Frontier-CoM}'s median solve times range from $2.83$ ms to $6.79$ ms across settings. 
A larger region size requires more expansion steps, while the beam width and expansion limit  remain fixed. \textsc{Frontier-CoM} therefore maintains millisecond-scale solve times.
The baseline solve times vary nonmonotonically with region size $k$. For $k\leq25$, solve times decrease as $k$ increases in many settings, indicating that MILP difficulty depends jointly on region size and the resulting feasible-region structure. Some region sizes yield optima that are easier to find and certify. At $k\geq30$, solve times for Easy and Medium settings increase sharply, suggesting that certifying global optimality requires exploring more competing connected regions and substantially prolongs branch-and-bound search. Across the available settings, setting-level median solve times range from $0.35$ to $8.52$ seconds  for \textsc{Gurobi} and from $3.09$ to $3501.12$ seconds for \textsc{SCIP}.

Across all available region sizes and difficulty levels, the setting-level median paired speedup ranges from $715\times$ to $6.36\times10^5\times$ over \textsc{SCIP}, from $101\times$ to $1305\times$ over \textsc{Gurobi}, and from $15.1\times$ to $33.6\times$ over \textsc{Greedy}. Together with the high exact-match rate in Section~\ref{sec:fixed-quality}, Figures~\ref{fig:runtime-scaling-v} and~\ref{fig:runtime-scaling-k} show that \textsc{Frontier-CoM} maintains millisecond-scale runtimes across different voxel counts and region sizes while achieving accurate region recovery.

%% file: usecase.tex
\section{Brain Region Discovery Use case}
\label{sec:brain-case} 

\begin{figure}[t]
  \centering
  \includegraphics[width=\columnwidth,trim=3bp 3bp 3bp 6bp,clip]{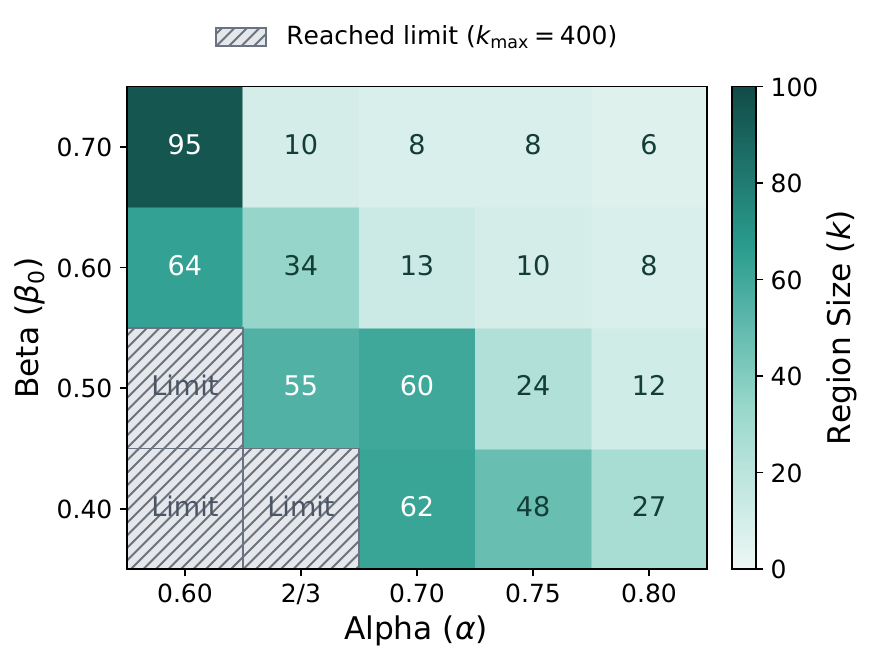}
    \caption{Effect of $\alpha$ and $\beta_0$ on adaptive stopping.
    Cell labels and colors indicate the size $k$ of the representative region (highest $J_{\alpha,\beta_0}$).
    Hatching marks results that reach $k_{\max}=400$.}
    \Description{Parameter grid showing the region size and objective
    value of one representative result for each combination of alpha
    and beta zero.}  
    \label{fig:adaptive-parameter-grid}
    \end{figure}

\textbf{RQ5} investigates how \textsc{Frontier-CoM} performs for a brain region discovery problem. 
A brain fMRI dataset is a collection of functional magnetic resonance imaging (fMRI) scans that measure brain activity over time by tracking blood-oxygen-level-dependent (BOLD) signal changes. Because active brain regions draw more oxygenated blood, these datasets capture dynamic time series of 3D brain volumes (made of voxels) rather than a single static picture. 
%This section evaluates \textsc{Frontier-CoM} on real fMRI data. 
We evaluate \textsc{Frontier-CoM} for a region discovery over a brain  fMRI, provided by our neuroscientist collaborator, as the  input field. 
An expert-annotated posterior cingulate cortex (PCC) region serves as the seed region for constructing a 3D scalar field that measures the functional association of each brain voxel with the PCC. Prior studies show that functional associations form spatially localized clusters in the brain, appearing as high-correlation regions in voxelwise maps~\cite{sepulcre2010organization,tomasi2010functional}, and that local functional association decays with distance~\cite{christova2018invariant}. 
We first examine the adaptive region sizes discovered by \textsc{Frontier-CoM} and then compare it with CkSPM \textsc{greedy}~\cite{chen2025supermodular} and \textsc{Gurobi} at matched region sizes. Finally, we interpret the discovered regions based on prior studies of PCC functional parcellation.

\subsection{Brain fMRI Dataset and Seed Query}
\label{sec:fmri-query}

For our experiments, we use an fMRI array of shape $(63,76,55,400)$.  
%We are given an expert-annotated posterior cingulate cortex (PCC) region that serves as the seed region for constructing a 3D scalar field that measures the functional association of each brain voxel with the PCC. 
%The fMRI array has shape $(63,76,55,400)$. 
Let $P$ denote the expert-annotated PCC region containing $865$ voxels. The search seeks regions outside the seed that are strongly associated with the PCC, spatially connected, and geometrically compact. 
The input is a 3D scalar field in which a value $c_v$ measures the association between candidate voxel $v$ and the PCC. We compute $c_v=\frac{1}{|P|}\sum_{s\in P}\xi(X_s,X_v)$, where $X_s$ and $X_v$ are the fMRI signals of PCC seed voxel $s$ and candidate voxel $v$, and $\xi$ is the Chatterjee rank correlation~\cite{chatterjee2021new}. After excluding PCC voxels and non-target regions such as brain-external areas and blood vessels, $101,263$  candidate brain voxels remain. We normalize each $c_v$ by the maximum value over the field and continue to use the normalized values for $c_v$.

\subsection{Discovery Results}
\label{sec:brain-results}

%\noindent\textbf{Adaptive stopping.} 
\noindent\textbf{Adaptive Region Size.} On the normalized field, we use the objective and search settings from Section~\ref{sec:adaptive-evaluation}, with maximum region size of $400$ to accommodate larger regions in real data. 
%increasing only $k_{\max}$ from $120$ to $400$ to accommodate larger regions in real data. 
For hyperparameter fine-tuning, like for previous experiments, 
%we scan $\alpha$ around the tuning-selected value $2/3$, which also serves as the 3D reference value, and vary $\beta_0$ around its tuning-selected value $0.6$. We use
we vary  $\alpha\in\{0.60,2/3,0.70,0.75,0.80\}$ and $\beta_0\in\{0.40,0.50,0.60,0.70\}$. 
For each setting, we report one representative result selected by highest $J_{\alpha,\beta_0}$. Figure~\ref{fig:adaptive-parameter-grid} reports the discovered region sizes for all hyperparameter settings. Of the $20$ settings, $17$ stop before reaching maximum size, at $14$ region sizes from $k=6$ to $95$; the remaining $3$ reach the maximum size of $400$. 
%$k_{\max}=400$. 
Increasing either $\alpha$ or $\beta_0$ strengthens the CoM penalty and generally produces smaller regions.

\begin{figure}[t]
  \centering
  \includegraphics[width=\columnwidth]{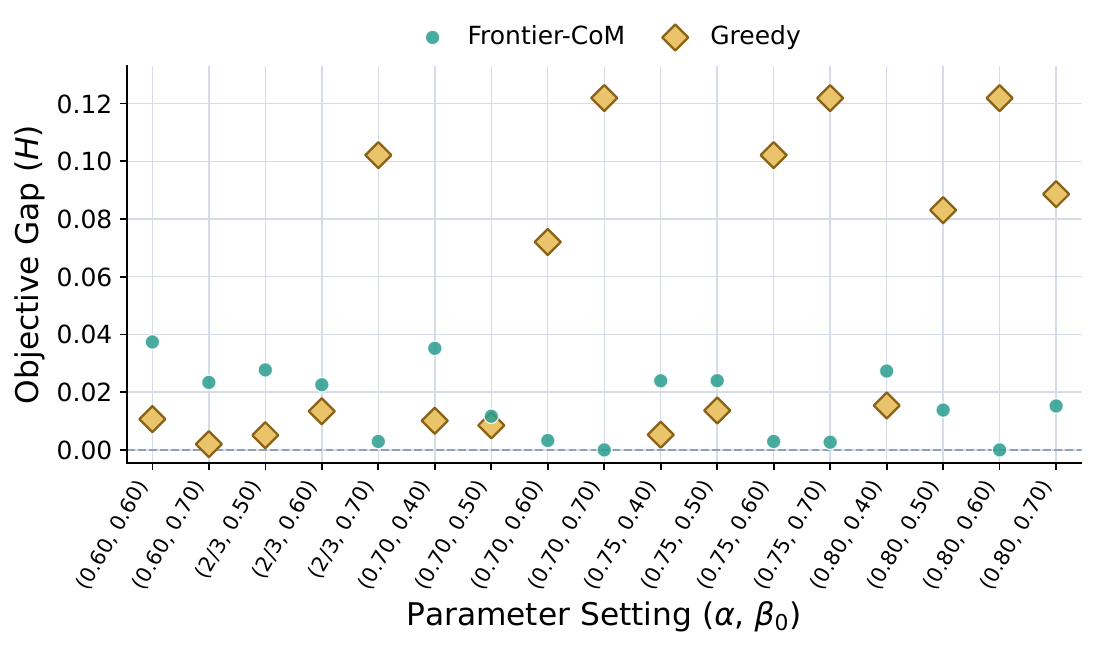}
  \caption{Brain-region comparison: objective gaps to the fixed-size MILP optimum across $\alpha$ and $\beta_0$ settings.}
  \Description{Relative objective gaps for \textsc{Frontier-CoM} and \textsc{greedy} across 13 region sizes, with bounded gaps at size 146 where \textsc{gurobi} reaches the time limit. \todo{combining figure 6 and 7 may save some space.}}
  \label{fig:fmri-quality}
\end{figure}

\noindent\textbf{Solution Quality and Runtime.} Note that the baselines,  CkSPM \textsc{greedy} and \textsc{gurobi}, do not perform adaptive region size selection and require a fixed input size. Therefore, we run CkSPM \textsc{greedy} and \textsc{gurobi} at the $14$ region sizes selected above. Section~\ref{sec:baseline} derives a fixed-size objective-gap bound using the CkSPM \textsc{greedy} guarantee under the surrogate objective $H$. We use $H$ to compute objective gaps and compare solution quality across the three methods, with $\lambda=0.1$ as in the synthetic experiments. Figure~\ref{fig:fmri-quality} compares objective gaps across region sizes. 
For small regions with $k=6$ to $13$, \textsc{Frontier-CoM} has an objective gap of at most $1.52\%$ from the \textsc{gurobi} optimum, compared with $7.21\%$--$12.19\%$ for \textsc{greedy}. For $k\geq24$, \textsc{greedy} is usually closer to the \textsc{gurobi} optimum; however, \textsc{Frontier-CoM} remains within $3.74\%$ at every size for which \textsc{gurobi} certifies optimality.

\begin{figure}[t]
  \centering
  \includegraphics[width=\columnwidth]{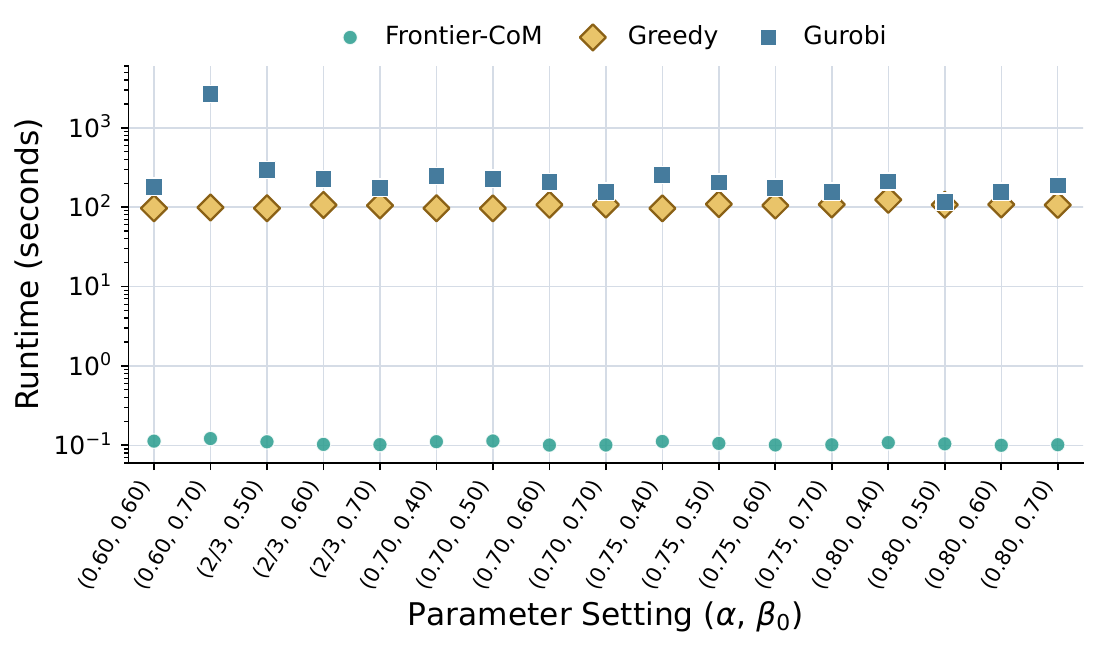}
   \caption{Brain-region comparison: runtimes across $\alpha$ and $\beta_0$ settings.}
   \Description{Runtime comparison of \textsc{Frontier-CoM}, \textsc{greedy}, and \textsc{gurobi} across 13 region sizes. \textsc{gurobi} reaches the 30-hour limit at size 146.}
  \label{fig:fmri-runtime}
\end{figure}

As shown in Figure~\ref{fig:fmri-runtime}, \textsc{Frontier-CoM} runs in roughly 100 ms, while \textsc{Greedy} takes roughly 100 s, yielding paired speedups of $813.51\times$--$1145.19\times$ with a geometric mean of $981.08\times$.
At sizes where global optimality is certified, the paired speedups over \textsc{gurobi} are $1.12\times10^3\times$--$2.20\times10^4\times$ with a geometric mean of $2126\times$. We compute the normalized radial dispersion $\widehat D(S)=D(S)/|S|^{4/3}$ and boundary-regularity coefficient $\widehat C_{\mathrm{reg}}(S)=|\delta(S)|/|S|^{2/3}$ for each \textsc{Frontier-CoM} region. For $k\leq13$, their mean values are $0.454$ and $6.416$, compared with $0.487$ and $7.723$ for $k\geq24$. A smaller $\widehat D(S)$ indicates a more concentrated voxel distribution, while a smaller $\widehat C_{\mathrm{reg}}(S)$ indicates a more regular boundary. These results suggest that smaller regions better satisfy the PRLS-1 geometric regularity conditions (Section~\ref{sec:data-assumptions}). 

% \begin{figure*}[t]
%   \centering
%   \includegraphics[width=0.8\textwidth]{figures/brain.pdf}
%   \caption{Spatial comparison of regions discovered from a PCC seed: overview in (a) and the two region families in (b) and (c). \textsc{Frontier-CoM} and \textsc{gurobi} identify both families, whereas \textsc{greedy} identifies only the dorsal family.}
%   \Description{Brain overview and orthogonal slices showing two adaptive region families and their agreement with reference boundaries. }
%   \label{fig:fmri-regions}
% \end{figure*} 

\begin{figure}[t]
  \centering
  \includegraphics[width=\columnwidth]{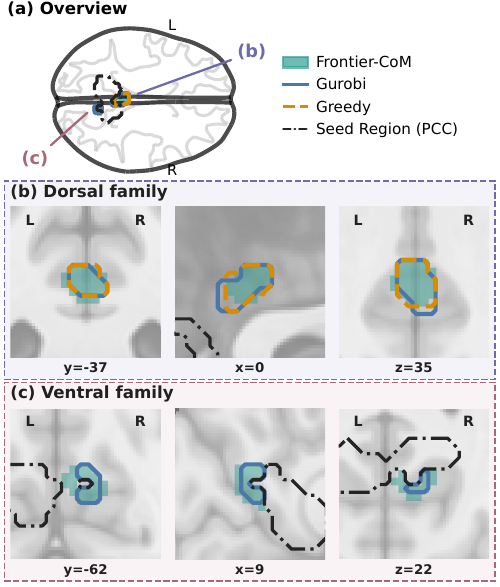}
  \caption{Spatial comparison of regions discovered from a PCC seed: overview in (a) and the two region families in (b) and (c). \textsc{Frontier-CoM} and \textsc{gurobi} identify both families, whereas \textsc{greedy} identifies only the dorsal family.}
  \Description{Brain overview and orthogonal slices showing two adaptive region families and their agreement with reference boundaries. }
  \label{fig:fmri-regions}
\end{figure}

\noindent\textbf{Spatial Region Families.} The $17$ representative regions form two spatial groups: regions within each group overlap, while the two groups are disjoint. Taking the union of regions within each group yields a dorsal family and a ventral family, formed from regions discovered under five and twelve distinct hyperparameter settings. We define these families from the representative \textsc{Frontier-CoM} regions and assign baseline regions to them based on spatial overlap. \textsc{gurobi} also identifies both families, whereas \textsc{greedy} identifies only the dorsal family. Figure~\ref{fig:fmri-regions} shows the spatial relationships among regions discovered by the three methods. The dorsal family spans region sizes $k=24$--$95$. It lies dorsal to the PCC and extends into the adjacent precuneus, within a key connectivity region of the default-mode network~\cite{fransson2008precuneus}, and shows strong association with the PCC seed. The mean IoU between \textsc{Frontier-CoM} and \textsc{greedy} regions is $0.728\pm0.116$. At $k=48$, $55$, $60$, $62$, $64$, and $95$, the dorsal-family union covers $97.9\%$, $98.2\%$, $98.3\%$, $95.2\%$, $95.3\%$, and $72.6\%$ of the \textsc{gurobi}-optimal voxels. The ventral family spans region sizes $k=6$--$64$. It lies adjacent to the ventral PCC. Prior studies report distinct functional connectivity patterns for the dorsal and ventral PCC~\cite{leech2011fractionating}, with the ventral PCC showing the strongest connectivity to the default-mode network~\cite{fan2019dorsal}. For $k=6$--$34$, all \textsc{gurobi}-optimal regions lie within the \textsc{Frontier-CoM} family union, whereas \textsc{greedy} misses this family.

%% file: relatedwork.tex
\section{Related Work}
\noindent\textbf{Scientific Region Extraction.} 
TITAN identifies connected storm volumes using reflectivity and volume thresholds~\cite{dixon1993titan}.
The getsources method detects and extracts sources across multiple spatial scales and wavelengths~\cite{men2012multi}.
In fMRI, Select and Cluster combines correlation-based voxel selection with spatially compact functional clustering~\cite{dongiovanni2016select}.
FellWalker follows local gradients to partition scalar arrays into disjoint emission clumps~\cite{berry2015fellwalker}.
Together, these methods delineate regions using detection or segmentation criteria tailored to their respective applications. \textsc{Frontier-CoM} addresses a set optimization problem that jointly considers region value and geometric compactness under spatial connectivity, without prespecifying region sizes.

\noindent\textbf{Connected Region Optimization.}
Maximum-weight connected subgraph (MWCS) methods maximize total node weight under connectivity constraints, while generalized MWCS also considers edge weights~\cite{el2014solving,loboda2016solving}.
In image segmentation, graph-cut formulations minimize an energy function combining data terms and boundary regularization, while connectivity priors impose additional global constraints on the selected region~\cite{vicente2008graph}.
These formulations do not directly capture the radial dispersion penalty in $J_{\alpha,\beta_0}$, which depends on both the region's CoM and its size.
For prescribed region sizes, connected $k$-subgraph optimization maximizes subgraph density, while CkSPM maximizes a decomposable nonnegative monotone supermodular objective~\cite{chen2017finding,chen2025supermodular}.
Their approximation guarantees do not directly apply to $J_{\alpha,\beta_0}$, which is generally neither submodular nor supermodular and need not be monotone.
However, CkSPM applies to our internal-edge objective $H$ and serves as a fixed-size optimization baseline (Section~\ref{sec:baseline}).

\noindent\textbf{Package and Spatial
Queries.}
SciDB and RasDaMan support storage and query processing for multidimensional arrays~\cite{brown2010overview,baumann1998multidimensional}.
PaQL expresses collective constraints over tuple sets~\cite{brucato2018package}, while SketchRefine and Progressive Shading improve package-query scalability through data partitioning and hierarchical refinement~\cite{brucato2018package,mai2023scaling}. Set optimization algorithms have also been developed for result diversification~\cite{drosou2012disc,chen2025efficient}, representative subset selection~\cite{shetiya2019unified}, and package recommendation~\cite{shahbazi2026weighted}.
Searchlight integrates constraint programming into array-database execution for large-scale data exploration~\cite{kalinin2015searchlight}.
Flood accelerates multidimensional range queries with predicates by optimizing index structures and data layouts~\cite{nathan2020learning}.
Spatial-keyword query processing further combines spatial and textual predicates to efficiently retrieve matching objects~\cite{lee2015processing,sheng2023wisk}.
MaxRS finds a fixed-size rectangle that maximizes the sum of point weights~\cite{choi2012scalable}, while BRS extends this setting to monotone submodular aggregate scores~\cite{feng2016towards}.
Progressive top-$k$ subarray queries search fixed-size subarrays satisfying selection conditions and use score upper bounds to avoid evaluating all candidates~\cite{choi2019progressive}.
Attribute-aware similar region search (ASRS) finds a rectangular region of the same size as a query region by comparing aggregated attribute characteristics~\cite{feng2019finding}.
These methods assume a fixed region shape and size.
LCMSR and ORS-SM support arbitrarily shaped connected regions under edge-length or cost budgets~\cite{cao2014retrieving,chen2020optimal}, and M-BRS discovers spatial mixture regions subject to a maximum size through subgraph expansion~\cite{skoutas2021discovering}.
\textsc{Frontier-CoM} instead allows region size to emerge during the search while incorporating spatial compactness into the growth process.

%% file: discussion.tex
\section{Discussion and Conclusion}

We presented \textsc{Frontier-CoM} for region discovery in large 3D scalar fields, using a scale-compensated CoM gain to guide region growth and adaptive stopping. Our analysis establishes theoretical guarantees for adaptive stopping and fixed-size solution quality. Experiments demonstrate accurate region recovery and orders-of-magnitude speedups over baselines. An fMRI case study identifies two neuroscientifically meaningful spatial families. The method may further support storm-core discovery in meteorology~\cite{bowman2017gridrad}, remote-sensing analysis~\cite{seto2021precipitation}, and compact-source discovery in astronomy~\cite{schuller2020sedigism}. Future work will integrate \textsc{Frontier-CoM} with scientific array systems and extend it to distributed and dynamically updated scalar fields.

% \begin{acks}
%  This work was supported by the [...] Research Fund of [...] (Number [...]). Additional funding was provided by [...] and [...]. We also thank [...] for contributing [...].
% \end{acks}

% \clearpage

\bibliographystyle{ACM-Reference-Format}
\bibliography{sample}